%% file: main.tex
\documentclass[a4paper,fleqn]{cas-sc}

\usepackage[numbers]{natbib}

\def\tsc#1{\csdef{#1}{\textsc{\lowercase{#1}}\xspace}}
\tsc{WGM}
\tsc{QE}

\usepackage{float}

\usepackage{lineno}

\begin{document}
\let\WriteBookmarks\relax
\def\floatpagepagefraction{1}
\def\textpagefraction{.001}

\shorttitle{}    

\shortauthors{Makrakis}  

\title [mode = title]{Experimental Observations on the Impact of MAC Constructions on IEC 61850 GOOSE Performance}  

\tnotemark[1] 

\tnotetext[1]{} 

%

\author[1]{Georgios Michail Makrakis}
[
    orcid=0000-0002-1280-6568
]

\cormark[1]

\fnmark[1]

\ead{georgemakrakis88@gmail.com}

\ead[url]{https://georgemakrakis.github.io/}

\credit{Conceptualization, Data curation, Investigation, Methodology, Project administration, Resources, Software, Validation, Visualization, Writing – original draft, Writing – review \& editing. }

\affiliation[1]{organization={Independent Cybersecurity Researcher}
            }







\cortext[1]{Corresponding author}

\fntext[1]{}


\input{0-Abstract}




\maketitle


\section{Introduction}\input{1-Intro}

\section{Background}\input{2-Background}

\section{Related Work}\input{3-Related_Work}

\section{System Design}\input{4-System_Design}

\section{Experimental Results}\input{5-Experiments}

\section{Conclusions}\input{6-Conclusions}









\appendix

\section{Acknowledgments}
\label{apdx:acks}

We sincerely thank the anonymous reviewers for their insightful comments and valuable suggestions.

\section{Declaration of generative AI and AI-assisted technologies in the manuscript preparation process}
\label{apdx:AI_ssage}

\textbf{Statement:} During the preparation of this work, the author(s) used Codex with GPT 5.6-Sol in order to:

\begin{itemize}
    \item Debug the setup i.e., network configuration in switch and end devices.
    \item Improve the appearance of the included figures, without however influencing the underlying data analysis.
\end{itemize}

After using this tool/service, the author(s) reviewed and edited the content as needed and take(s) full responsibility for the content of the published article.

\section{Data Availability}
\label{apdx:data}

The source code, data from the experimental setup and configuration of the used devices is provided in the following:

\begin{itemize}
    \item Source Code with the IEC 62351-6 GOOSE Security Extension applied to libiec61850 \cite{goose_security_github}.
    \item Dataset with the raw measurements acquired from the experiments described in this work along with the intermediate results for the presented statistics \cite{goose_security_zenodo}.
    \item The full images of both the BeagleBone Black and the Raspberry Pi used can be provided on demand.
\end{itemize}

\printcredits

\bibliographystyle{elsarticle-num}

\bibliography{references}



\end{document}

%% file: 0-Abstract.tex
\begin{abstract}
The GOOSE protocol, used for time-critical communication in electrical substation automation systems, is an important component of cyber-physical electrical infrastructure. The original GOOSE communication mechanism does not provide cryptographic message authentication, and given the criticality of substation operations, there is a need to add this protection with minimal operational impact. IEC 62351-6 provides a standardized way to accommodate this by introducing a security extension field for GOOSE that supports message authentication and integrity protection using Message Authentication Codes. In this work, we experimentally evaluate the computational impact of various MAC constructions in the context of IEC 62351-6. Our observations demonstrate that the keyed BLAKE2s consistently exhibits the lowest measured mean delays across all evaluated frame sizes and devices, followed by ASCON-MAC and HMAC-SHA256. To facilitate reproducibility, we publicly share the raw measurements, source code, and experimental setup, enabling the research community to evaluate, replicate, and extend our work.
\end{abstract}

%% file: 1-Intro.tex
\label{sec:intro}

The existing fleet of electrical substations is being modernized worldwide, with their interconnected Cyber-Physical Systems (CPSs) becoming increasingly digitized to accommodate the modern needs of the grid \cite{santos2024conventional}. In this transition, cybersecurity plays a paramount role in ensuring the well-functioning of these environments \cite{gaspar2023smart}. What is now known as Substation Automation Systems (SAS) employ Ethernet-based communication and control according to IEC 61850 \cite{61850-1}, replacing legacy I/O hardwired solutions. This change enables multiple devices to exchange information over a common communication infrastructure without requiring dedicated point-to-point wiring, while facilitating the modification and expansion of the substation infrastructure through Intelligent Electronic Devices (IEDs) \cite{falk2018iec}. However, as with many protocols that exist in Operational Technology (OT) environments under CPSs, the Generic Object-Oriented Substation Event (GOOSE) and Sampled Value (SV) protocols from IEC 61850 were designed primarily with a focus on communication performance and interoperability between different equipment, rather than security. This lack of security consideration is further influenced by the stringent timing requirements associated with these messages.

As real-life cyberattacks continue to target the electrical sector, spanning from the Ukraine 2015 and 2016 attacks \cite{case2016analysis}, \cite{cherepanov_industroyer_2017} to those of Ukraine in 2023 \cite{mandiant_microscada_ukraine_2023} and Poland in 2025 \cite{cert_polska_2025}, providing secure communications for SAS protocols is gaining increasing attention. To accommodate the overall security of these protocols through cryptographic message protection, the IEC 62351-6 standard \cite{62351-6} introduces security extension formats for GOOSE based on Message Authentication Codes (MACs). The standard deliberately excludes payload encryption from the scope of GOOSE due to the stringent real-time constraints of these messages, leaving it for usage with routable-GOOSE (R-GOOSE) and routable-SV (R-SV) that span outside the premises of a single SAS. Consequently, the selection of MAC algorithms for GOOSE becomes an important consideration, as the applied mechanism should provide the required protection while introducing minimal impact on the stringent time delivery requirements ($\sim$ 3ms) of GOOSE messages. This motivates the need to experimentally evaluate the performance and overhead introduced by different MAC constructions when applied to GOOSE communications.

Previous research has evaluated message authentication and integrity using MAC constructions, as well as confidentiality protection through encryption, despite these not being mandated by the IEC 62351-6 standard. These studies primarily focused on HMAC-SHA256, AES-GMAC, digital signatures, and MAC-based schemes for securing GOOSE and R-GOOSE communications. Additionally, AEAD-based approaches using AES demonstrated the ability to provide both confidentiality and message authentication for GOOSE messages while meeting the strict 3 ms timing requirement. However, most of this prior work lacks sufficient details about the experimental setups, source code, and conditions, as well as access to raw results, limiting the wider community's ability to evaluate, replicate, and extend their research.

Building upon this past work, this paper conducts an experimental evaluation and comparison of MAC constructions to investigate their applicability to the GOOSE protocol. We evaluate HMAC-SHA256, BLAKE2b, BLAKE2s, and ASCON-MAC for providing authenticity and integrity protection to GOOSE messages, in the context of IEC 62351-6. Using a realistic network setup and resource-constrained physical devices acting as IEDs, we assess the applicability of these algorithms under the considered operating conditions. To ensure reproducibility, we make the experimental data, source code, and configuration of the experimental setup publicly available.

Overall, in this paper we aim to provide answers to the following two research questions (RQs):
\begin{itemize}
    \item \textbf{RQ1}: How much computational overhead do different MAC constructions introduce during GOOSE communications on constrained devices?
    \item \textbf{RQ2}: How does the newly introduced ASCON-MAC algorithm affect the overall protocol performance compared to alternative cryptographic algorithms?
\end{itemize}

The results demonstrate that the considered MAC constructions can provide authenticity and integrity protection with relatively low computational overhead for the generation and processing of GOOSE messages, with BLAKE2s consistently exhibiting the lowest measured processing times across the evaluated frame sizes and platforms, followed by ASCON-MAC and HMAC-SHA256. Furthermore, the measured overhead remains limited compared with the default, non-protected GOOSE case, with no drastic changes observed across the considered cases.

The contributions of this work are outlined as follows:
\begin{itemize}
    \item We experimentally evaluate the computational performance of MAC constructions when applied to the authentication and integrity protection of GOOSE messages across different frame sizes and devices.
    \item We provide an detailed analysis of the performance of each MAC construction and the computational overhead introduced to GOOSE communications.
    \item We provide a publicly available setup of ``Compute-Constrained''/``Latency-Constrained'' devices, source code and raw measurements for reproducibility and extension purposes (see Appendix \ref{apdx:data}).
\end{itemize}

The rest of the paper is structured as follows: in Section \ref{sec:background_1} we present background information about GOOSE and the cryptographic algorithms used in this paper. Then in Section \ref{sec:related_work} the related work around cryptographic protection for GOOSE messages is presented. Sections \ref{sec:system_design_1} and \ref{sec:experiments_1} examine the setup for the experiments conducted in this research, and discuss the observations of those experiments, respectively. Finally, we conclude the paper in Section \ref{sec:conclusions}.

%% file: 2-Background.tex
\label{sec:background_1}

In this section, we present all the necessary information for the GOOSE protocol, followed by details regarding the cryptographic algorithms that are relevant to the work in this paper.

\subsection{GOOSE and Security Extension}
\label{sec:goose_sec_ext}

The IEC 61850 specification \cite{61850-1} defines a comprehensive set of requirements related to equipment, services, and communication interfaces in modern SAS. These systems rely on Ethernet-based communication rather than traditional hardwired I/O solutions. In deployments conforming to the IEC 61850 standards, multiple Quality of Service (QoS) requirements must be satisfied to support reliable operation. The primary protocols of interest in IEC 61850-based substations include: 

\begin{itemize}
    \item \emph{ Sampled Values (SV) protocol} - Employed to continuously send current and voltage transformer (CT and PT) measurements,
    \item \emph{Generic Object Oriented Substation Event (GOOSE) protocol} - Transmits periodic heartbeat messages and bursts of data in the cases of control and protection events,
    \item \emph{Manufacturing Message Specification (MMS) protocol} - Transmits general purpose and SCADA data asynchronously, and
    \item \emph{Precision Time Protocol (PTP)} - Allows precise timing over Ethernet for synchronization purposes of the devices.
\end{itemize}

Among these, SV and GOOSE are widely regarded as time-sensitive protocols operating under a publisher/subscriber communication model, whereas MMS and PTP are primarily used for non-time-critical applications. For both inter- and intra-substation communications, Table \ref{tab:message_types_constraints} summarizes the delivery time constraints imposed by the IEC 61850 standard.

\begin{table}[H]
  \caption{Message Types and Time Constraints in IEC 61850 Edition 2 (adopted from \cite{hou_iec_2008}).}
  \label{tab:message_types_constraints}
  \begin{tabular}{lc}
    \toprule
   Message Type & Time Constraints\\
    \midrule
    {1A - Fast Messages (Trip) - GOOSE} & {$\leq 3 ms$}\\
     \hline
    {1B - Fast Messages (Other) - GOOSE} & {$\leq 20 ms$}\\
     \hline
    {2 - Medium Speed Messages - SV} & {$\leq 100 ms$}\\
     \hline
    {3 - Low Speed Messages - MMS} & {$\leq 500 ms$}\\
     \hline
    {4 - Raw Data - SV } & {$\leq 3 ms$}\\
    \hline
    {5 - File transfer functions - MMS} & {$\leq 1000 ms$}\\
    \hline
    {6 - Time synchronization messages } & {(None)}\\
  \bottomrule
\end{tabular}
\end{table}

In this work, we focus exclusively on the exchange of GOOSE messages of Type 1A, and the evaluation of cryptographic authentication measures that might affect the timely delivery of such messages. GOOSE encapsulates the application data directly into raw Ethernet frames (EtherType 0x88B8), and  employs a multicast communication model, enabling the simultaneous dissemination of substation event messages to multiple IEDs. Upon the occurrence of an event, the logic processor of an IED (i.e., IED1) generates a GOOSE message, which is subsequently encoded and formatted by the communication processor before being transmitted over the network. At the receiving IED (i.e., IED2), the message undergoes decoding and processing in the reverse order. Accordingly, the total transfer time or End-to-End (E2E) latency of a GOOSE message can be expressed as:

\begin{equation}
    t_{transfer} = t_a + t_b + t_c
\end{equation}

where $t_a$ and $t_b$ denote the processing times associated with message encoding and decoding at IED1 and IED2, respectively, and $t_c$ represents the communication channel delay.

To protect the otherwise plaintext GOOSE communications, the IEC 62351-6 \cite{62351-6} standard introduces a security extension within these message formats to accommodate MACs that provide data integrity and authenticity. The normative profile in IEC 62351-6 is deliberately lightweight and Layer-2 oriented so that protection can be applied without changing the core semantics or the publisher/subscriber multicast delivery model. The standard therefore specifies how an Extension (security) field is appended to the GOOSE PDU, how its sub-fields are encoded, and which octets of the PDU are covered by the integrity computation.

\begin{figure}
  \centering
  \includegraphics[width=0.8\linewidth]{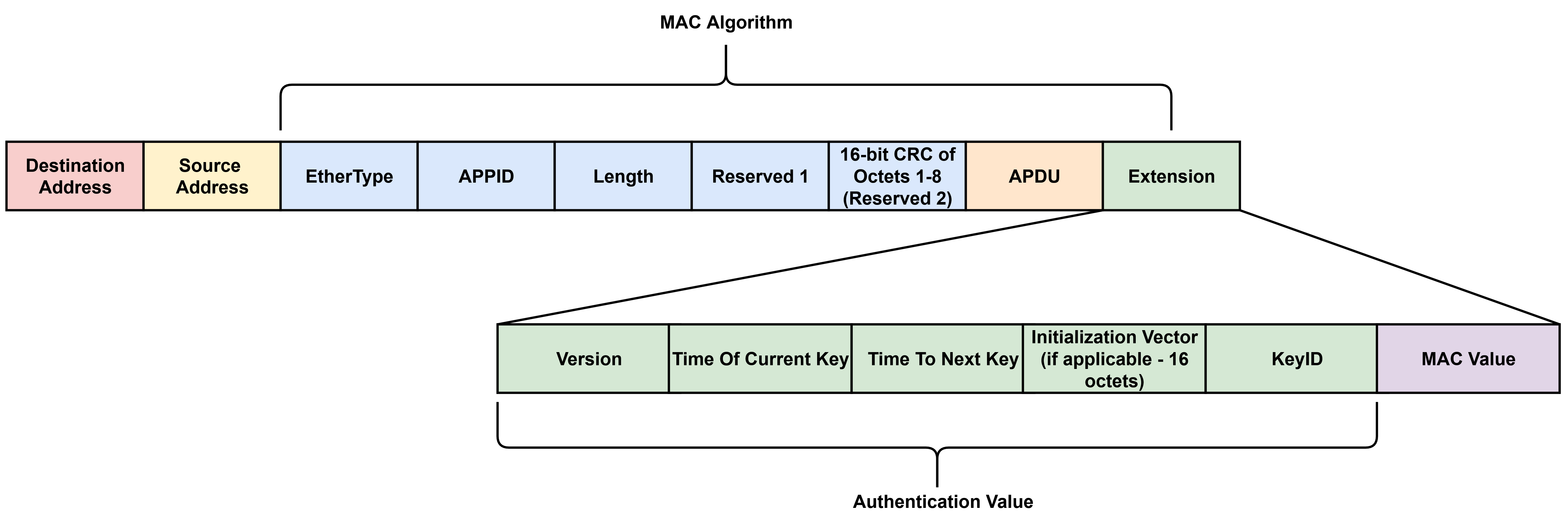}
  \caption{The GOOSE protocol security extension based on IEC 62351-6.}
  \label{fig:goose_sec_extension}
\end{figure}

To secure message integrity, the publisher computes a MAC over the GOOSE frame bytes beginning at the Ethertype and continuing through to the end of the Authentication Value sub-structure, as in Figure \ref{fig:goose_sec_extension}. This MAC is then placed in the MAC Value field of the security extension. When a message is received, each subscriber recomputes the same MAC (using the agreed key and algorithm) over the identical octet range and compares it to the received MAC to verify authenticity and integrity. The CRC placed in Reserved 2 is computed independently (i.e., 16-bit CRC as per ISO/IEC 13239) over the first eight bytes beginning at Ethertype and ending at Reserved 1, and is used for frame integrity checks at a different layer of processing.

The Authentication Value sub-structure (see Figure \ref{fig:goose_sec_extension}) contains several fields intended to support practical deployment of MAC-based schemes: 

\begin{itemize}
    \item \emph{Version} – Set to 1 by default, indicating the version of the authentication value format defined in IEC 62351-6.
    \item \emph{TimeOfCurrentKey} – Stores time-related metadata associated with the currently active key, enabling receivers to assess key validity and detect replayed or stale messages.
    \item \emph{TimeToNextKey} – Indicates the time remaining until the next key becomes active, supporting coordinated key rollover without the need for a separate control protocol.
    \item \emph{Initialization Vector (IV)} – An optional field used by algorithms that require a nonce or initialization value, such as block-cipher-based authentication schemes.
    \item \emph{KeyID} – Identifies the cryptographic key used to generate the MAC, allowing receivers to select the appropriate key material from a local key store or key-management service during verification.
\end{itemize}

IEC 62351-6 allows MAC-based (symmetric) authentication as the primary security mechanism for GOOSE communications, while explicitly excluding payload encryption from scope due to the stringent real-time constraints of these Layer-2 messages. Symmetric MACs, (e.g. HMAC variants) and block-cipher-based constructions (e.g., AES-GMAC or AES-GCM authentication tags), offer low computational overhead and limited protocol expansion, which is essential for meeting the sub-3 ms E2E delivery requirements. As such, implementations reported in the literature commonly evaluate HMAC-SHA variants and AES-GMAC as viable integrity-protection mechanisms. The latter require an initialization vector or nonce, whereas HMAC does not. Confidentiality mechanisms, including encryption, are instead applicable to R-GOOSE and other IP-based IEC 61850 profiles, where timing constraints are more relaxed and can accommodate the additional processing overhead.

\subsection{ASCON, HMAC-SHA256, BLAKE2b and BLAKE2s}
\label{subsec:crypto_algos}

The ASCON family of cryptographic primitives \cite{dobraunig2021ascon} was selected by the National Institute of Standards and Technology (NIST) as the winner of the Lightweight Cryptography (LWC) standardization process \cite{turan2024ascon}, due to its efficiency, compact implementation footprint, and suitability for resource-constrained environments. Although current NIST standardization covers only the Authenticated Encryption with Associated Data (AEAD) mode and not standalone MAC constructions based on ASCON\cite{dobraunig2024ascon}, in this work we consider ASCON-MAC for providing authenticity and integrity protection to GOOSE messages according to IEC 62351-6.

\begin{figure}
  \centering
  \includegraphics[width=0.7\linewidth]{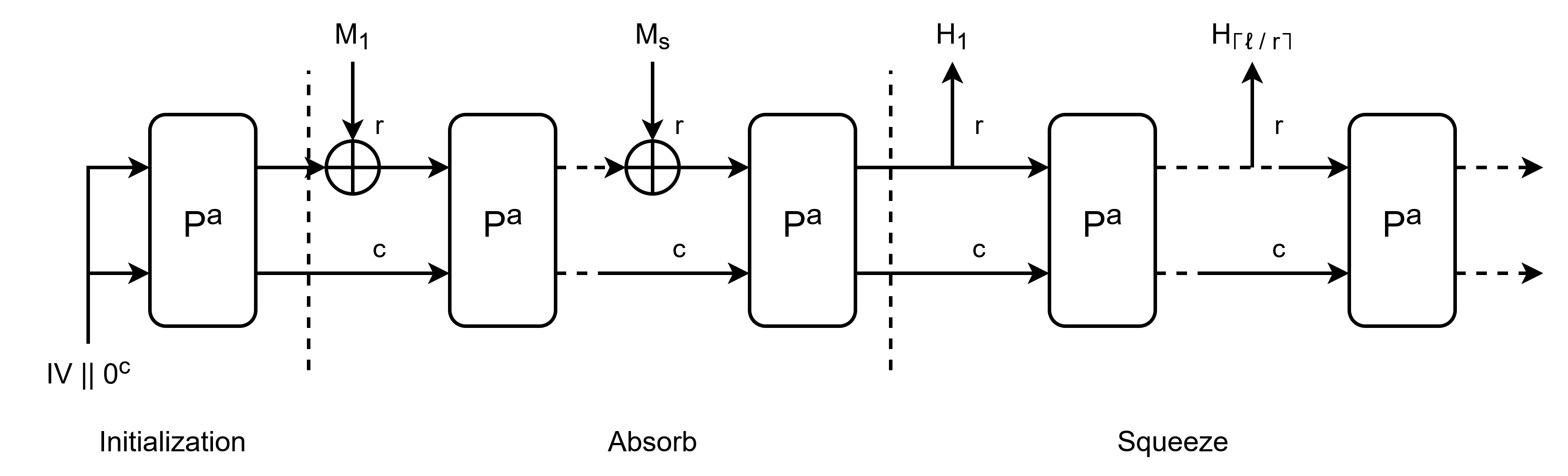}
  \caption{The mode of operation for ASCON based on sponge construction.}
  \label{fig:goose_ascon_mac_sponge}
\end{figure}

ASCON employs a sponge-based construction, enabling the reuse of the same lightweight permutation across multiple cryptographic functionalities. As shown in Figure \ref{fig:goose_ascon_mac_sponge}, following state initialization, message blocks are XORed with the state and the permutation is applied (absorption phase). The state is subsequently permuted to extract output blocks until the desired output length is obtained (squeezing phase). In the figure, $r$ and $c$ denote the rate and capacity, $M$ and $H$ the input message and output, $\ell$ the desired output length, $p^a$ the $a$-round permutation, $IV$ the initialization vector, and $M_i/H_i$ the message and output blocks, respectively.

On of the most widely used and standardized MAC construction is HMAC-SHA256, an instantiation of HMAC \cite{bellare1996message} with SHA-256 that combines a cryptographic hash function with a secret key to provide message integrity and authenticity. HMAC provides flexibility in the selection of the underlying hash function, upon which its computational performance and resource requirements depend. In practice, commonly used hash functions e.g., SHA-2 or SHA-3 variants are utilized.

BLAKE2b and BLAKE2s \cite{aumasson2014blake2} represent high-performance cryptographic hash functions that also support keyed operation for message authentication. BLAKE2s is optimized for 32-bit platforms, while BLAKE2b targets 64-bit architectures. Both constructions natively support message authentication through their keyed mode of operation, without requiring a separate HMAC construction.

%% file: 3-Related_Work.tex
\label{sec:related_work}
    
Most existing implementations in the literature used HMAC-SHA variants and AES-GMAC to evaluate the overhead of cryptographic protections on the 3 ms delivery constraint of GOOSE. One of the earliest works to do so was by Hussain et al. \cite{hussain_analysis_2019}. The researchers followed the IEC 62351-6 standard to secure GOOSE messages using the recommended MAC constructions, HMAC-SHA256 and AES-GMAC. Based on their setup, they observed that the AES-GMAC algorithm had the best timing performance, while the truncated HMAC-SHA256 had the lowest message size. However, the reported results included are ambiguous since MAC generation and verification were performed only in hardware, and communication delays were tested only in a simulated environment.

In a subsequent study, Hussain et al. \cite{hussain_review_2020} analyzed different schemes for providing Digital Signatures (DS) and authenticity/integrity protection via MAC for both GOOSE and R-GOOSE. They concluded that the RSA DS, as stipulated in the IEC 62351-6 standard for securing GOOSE, did not meet the timing considerations of IEC 61850. On the contrary, E2E delays imposed by MAC schemes did not exceed the 3 ms constraint, indicating that MAC constructions could be successfully applied to GOOSE messages. However, they noted that the requirement for pre-shared keys was a drawback of using MAC constructions.

The researchers in \cite{hussain_method_2020} presented a method to ensure confidentiality and message authentication of GOOSE messages using AEAD based on AES. Their results concluded that AEAD algorithms could be successfully applied to GOOSE messages while meeting the strict 3 ms delay requirements based on the Encrypt-then-MAC (EtM) method. However, this work did not clearly specify the network setup used or the statistical certainty evaluated. Subsequently, an evaluation of the BLAKE2s algorithm was presented by Hussain \cite{suhail_hussain_blake-2s_2025}. Although the researchers deviated from the cryptographic protection methodology defined in the IEC 62351 standard by protecting only dynamically changing fields in GOOSE (stNum, sqNum, and allData), they achieved a 41\% reduction in processing time compared to HMAC-SHA256 and AES-GMAC. Similar to other studies, the number of iterations used for statistical certainty was not reported.

The most recent evaluation of the security of GOOSE messages, focusing on authenticity and integrity, was performed by Banerjee and Banerjee \cite{banerjee_securing_2025}. In this work, the researchers compared AES-128-GMAC and ASCON-MAC for integrity protection, and AES-128-GCM and ASCON-AEAD for authenticated encryption. However, this study also had limitations, including the lack of information on whether the devices used for evaluation served as both publisher and subscriber or were separate devices and the number of executed iterations to derive the mean values. Additionally, the network details were not fully disclosed, except for the use of a 100 Mbps link. 

In this work, we evaluate cryptographic algorithms for achieving authenticity and integrity protection of GOOSE messages via MACs, in accordance with IEC 62351-6. Using a realistic network setup and resource-constrained physical equipment acting as IEDs, we provide a comprehensive analysis and evaluation of these algorithms to assess their applicability, along with publicly available data, code and setup.

%% file: 4-System_Design.tex
\label{sec:system_design_1}

This section describes the design of the system that was used for the evaluation of cryptographic primitives for GOOSE message authentication. Overall, we considered three devices, of which two were embedded devices that played the role of GOOSE publisher and subscriber, while the third was used to inject cross traffic into the network. 
The experimental setup was designed to provide a representative communication environment in which the processing overhead introduced by the authentication mechanisms can be evaluated under constrained computing resources and the presence of background network traffic.

\subsection{Devices Setup}

A BeagleBone Black (BBB) with a 1 GHz ARM Cortex-A8 32-bit CPU and 512 MB DDR3L of RAM, running Debian 10 (kernel 4.19.94-ti-r42), was considered as the first of the two embedded devices. An Raspberry Pi 3 Model B (RPi), equipped with a 1.2 GHz ARM Cortex-A53 64-bit CPU, 1 GB LPDDR2 of RAM, and Raspberry Pi OS Lite (32-bit Raspbian 13, kernel 6.18.34+rpt-rpi-v7), was included as the second embedded device. Both devices acted as GOOSE publishers and subscribers during the experiments. The two devices are considered ``Compute-Constrained''/``Latency-Constrained'' compared to conventional x86/64-based hardware, as they rely on ARM Application Processors (Cortex-A series) without dedicated hardware real-time co-processors. In particular, the Programmable Real-Time Units (PRUs) available on the BBB were not utilized in this work, such that the experiments evaluate the performance of the main ARM processor.

Furthermore, a Dell XPS 15 laptop running Windows 11 was utilized to inject UDP cross traffic into the network, providing background traffic equivalent to that considered by SAS. The cross traffic consisted of 100 packets/s transmitted towards each embedded device, with each packet having a size of 207 bytes. Both the BBB and RPi continuously listened for and received this background traffic during the experiments. This configuration was intended to ensure that the evaluation is not performed in an otherwise idle network, thus allowing the effect of the authentication mechanisms to be examined in the presence of additional traffic.

\begin{figure}
\centering
\includegraphics[width=0.6\linewidth]{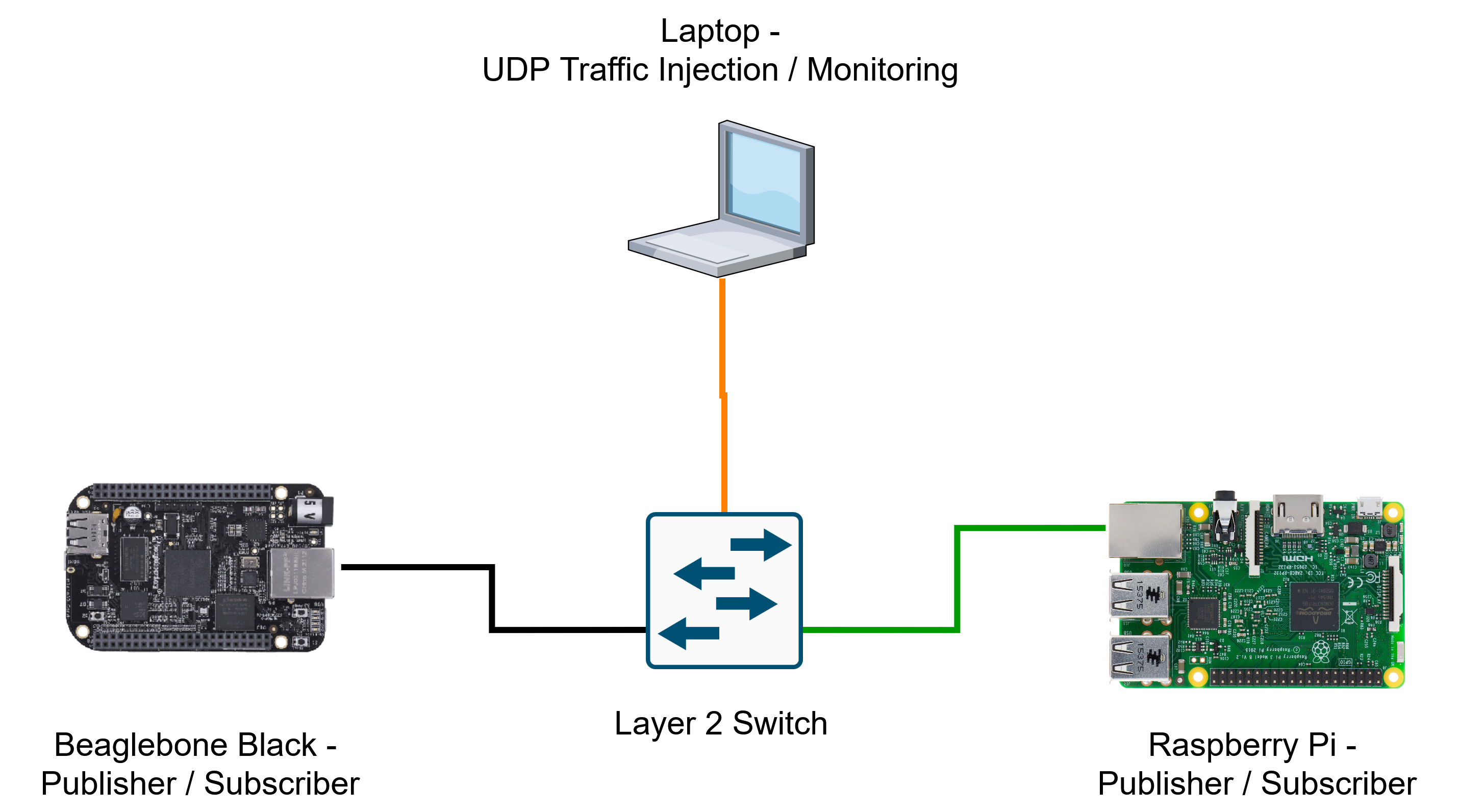}
\caption{The system setup considered in the evaluation of this work.}
\label{fig:exp_setup}
\end{figure}

Additional configuration was applied to the embedded devices to reduce sources of latency variation. In particular, the CPU scaling governor of both the BBB and RPi was configured to \emph{performance}, such that dynamic CPU frequency scaling is avoided during the experiments. This configuration was applied to reduce variations in processing time that could otherwise be introduced by changes in the operating frequency of the embedded processors.

For the BBB, interrupt coalescing on the Ethernet interface was disabled using the \emph{ethtool} configuration of the \emph{eth0} interface. More specifically, the \emph{rx-usecs}, \emph{rx-frames}, \emph{tx-usecs}, and \emph{tx-frames} parameters were set to zero. Consequently, packet processing is not intentionally delayed by Ethernet interrupt batching, which is particularly relevant for the latency measurements performed in this work. This configuration was applied to avoid packet-batching effects observed during the preliminary experiments. In addition, the \emph{wlan0} interface of the BBB and RPi were disabled during the experiments to prevent background wireless activity from introducing additional CPU interruptions while the device is processing network traffic. One SSH connection was left open in each device while acquiring the data to monitor the execution of experiments.

All devices were connected through 100 Mbps Ethernet links to a TP-Link switch configured to operate only at Layer 2. VLAN, IGMP snooping, and DHCP snooping were disabled in the switch configuration. Thus, the switch provided the required connectivity between the devices without the use of additional network segmentation or traffic-management mechanisms. 
The resulting network topology consisted of the Dell XPS 15 acting as the source of background UDP cross traffic
while the BBB and RPi exchanged the GOOSE traffic under evaluation. The experimental setup described above is also depicted in Fig. \ref{fig:exp_setup}.

\subsection{Software Setup}

The GOOSE frames were transmitted and received by the BBB and RPi by utilizing the open-source \emph{libiec61850} library \cite{libIEC61850}. For our evaluation, the following MAC constructions were considered:

\begin{itemize}
\item HMAC-SHA256
\item BLAKE2b (keyed mode)
\item BLAKE2s (keyed mode)
\item ASCON-MAC
\end{itemize}

For HMAC-SHA256 and BLAKE2b, the widely used libsodium library was utilized. For BLAKE2s, we adopted the official implementation provided in \cite{blake2s}. Finally, for ASCON-MAC, the optimized 32-bit version (opt32) from the official repository \cite{ascon-c} was integrated into the GOOSE publisher and subscriber code. Although ASCON-MAC is not among the ASCON variants standardized by NIST, it was considered in this work as an experimental message authentication mechanism for evaluating its performance against other cryptographic primitives when applied to the security of GOOSE communications under IEC 62351-6. The authentication of GOOSE frames followed the process described in Section \ref{sec:goose_sec_ext}. Notice that ASCON-MAC produces a 16-byte tag, while the rest of the considered primitives produce a 32-byte tag.

In the publisher, we considered a GOOSE frame publish period of 31~ms ($\sim$32 frames/s), relating to the ``Emergency operation'' of the T1-1 case study \cite{leon_real_2019}. Based on this frame rate, the publisher and subscriber were configured to exchange three variable-length GOOSE frames with sizes of 161, 209, and 269 bytes in the default case, i.e., when no GOOSE security mechanism was applied (marked as None). The same message sizes were subsequently used as the basis for the evaluation of each of the considered cryptographic primitives, with the corresponding Security Extension appended to the GOOSE message. The first frame size was selected to be close to the 160-byte message size reported in the T1-1 case study, while the remaining frame sizes allowed the effect of the authentication mechanisms to be evaluated across different GOOSE message lengths. With regards to the GOOSE authentication process, the cryptographic operation was performed at the publisher before the transmission of the GOOSE frame, while the corresponding verification operation was performed at the subscriber upon reception. 

The code for the publisher and subscriber, as well as the base library, was cross compiled into single statically linked binaries for ARM systems using the GNU C compiler for the armhf architecture (gcc-arm-linux-gnueabihf) in Ubuntu 24.04. The implementation based on libiec61850 and the extensions applied to support GOOSE Security based on IEC 62351-6 can be found in the GitHub repository (see Appendix \ref{apdx:data}.

%% file: 5-Experiments.tex
\label{sec:experiments_1}

In this section we exhibit the results from the experimental evaluation, that help us answer the two RQs, as stated in the Introduction. With regards to these RQs we also consider GOOSE messages of Type 1A, that have the stringent time constraint of {$\leq 3 ms$}. The presented results stem from the transmission and receival of 10,000 GOOSE frames for three different frame sizes (161, 209, 269), and the publish period of 31 ms ($\sim$32 frames/s) for both BBB and RPi. All the raw data as well as the results from the analysis, are publicly available in the Zenodo data repository (see Appendix \ref{apdx:data}).

\subsection{Device 1 - BeagleBone Black}

The following tables provide an analysis of the performance characteristics of the considered cryptographic algorithms when applied to GOOSE message protection on the BBB platform. Each table corresponds to a different GOOSE frame base size and reports the mean generation and processing delays for each algorithm, together with their standard deviation ($\sigma$) and variance ($\sigma^2$). These statistical measures provide an indication of both the central tendency and dispersion of the measured delays. In general, $\sigma$ and $\sigma^2$ in all cases are below two and three decimal points, respectively, indicating that the reported values remain close to the corresponding mean, with a high degree of consistency and negligible jitter.

More specifically, for the three different frame sizes presented in Tables \ref{tab:BBB_Size_161}, \ref{tab:BBB_Size_209} and \ref{tab:BBB_Size_269}, the best performance in both generation and processing is provided by the BLAKE2s algorithm. With regards to the remaining algorithms, HMAC-SHA256 and ASCON-MAC provide the next performance in both generation and processing, with HMAC-SHA256 providing slightly better results, particularly for the processing part of the communication.

\begin{table}[pos=H]
  \caption{BeagleBone Black - Mean Delays for GOOSE Frame Base Size 161}
  \label{tab:BBB_Size_161}
  \begin{tabular}{lcccccc}
    \toprule
    Algorithm & Generation (ms) & Gen. $\sigma$ & Gen. $\sigma^2$ & Processing (ms) & Proc. $\sigma$ & Proc. $\sigma^2$\\
    \midrule
    None & 0.014572 & 0.007338 & 0.000054 & 0.026070 & 0.012111 & 0.000147 \\
    HMAC-SHA256 & 0.059965 & 0.069140 & 0.004780 & 0.062171 & 0.059396 & 0.003528 \\
    BLAKE2b & 0.091904 & 0.086753 & 0.007526 & 0.096550 & 0.063923 & 0.004086 \\
    BLAKE2s & 0.049847 & 0.014274 & 0.000204 & 0.055802 & 0.016004 & 0.000256 \\
    ASCON-MAC & 0.059365 & 0.014515 & 0.000211 & 0.074846 & 0.088380 & 0.007811 \\
  \bottomrule
\end{tabular}
\end{table}

\begin{table}[pos=H]
  \caption{BeagleBone Black - Mean Delays for GOOSE Frame Base Size 209}
  \label{tab:BBB_Size_209}
  \begin{tabular}{lcccccc}
    \toprule
    Algorithm & Generation (ms) & Gen. $\sigma$ & Gen. $\sigma^2$ & Processing (ms) & Proc. $\sigma$ & Proc. $\sigma^2$\\
    \midrule
    None & 0.019201 & 0.058953 & 0.003475 & 0.056843 & 0.040415 & 0.001633 \\
    HMAC-SHA256 & 0.063852 & 0.016166 & 0.000261 & 0.095402 & 0.044139 & 0.001948 \\
    BLAKE2b & 0.092070 & 0.022809 & 0.000520 & 0.127753 & 0.066197 & 0.004382 \\
    BLAKE2s & 0.055509 & 0.015349 & 0.000236 & 0.089847 & 0.074273 & 0.005516 \\
    ASCON-MAC & 0.063273 & 0.039984 & 0.001599 & 0.107142 & 0.095932 & 0.009203 \\
  \bottomrule
\end{tabular}
\end{table}

\begin{table}[pos=H]
  \caption{BeagleBone Black - Mean Delays for GOOSE Frame Base Size 269}
  \label{tab:BBB_Size_269}
  \begin{tabular}{lcccccc}
    \toprule
    Algorithm & Generation (ms) & Gen. $\sigma$ & Gen. $\sigma^2$ & Processing (ms) & Proc. $\sigma$ & Proc. $\sigma^2$\\
    \midrule
    None & 0.023362 & 0.063212 & 0.003996 & 0.076159 & 0.072692 & 0.005284 \\
    HMAC-SHA256 & 0.072853 & 0.076436 & 0.005842 & 0.116263 & 0.067389 & 0.004541 \\
    BLAKE2b & 0.101621 & 0.076920 & 0.005917 & 0.152916 & 0.041357 & 0.001710 \\
    BLAKE2s & 0.062062 & 0.053800 & 0.002894 & 0.111492 & 0.074602 & 0.005565 \\
    ASCON-MAC & 0.070040 & 0.019270 & 0.000371 & 0.128726 & 0.079457 & 0.006313 \\
  \bottomrule
\end{tabular}
\end{table}

Overall, and following the trend indicated by the default case (None), the processing part of the GOOSE frames requires slightly more time to be performed for each MAC algorithm. With regards to this part, an interesting case can be observed in Table \ref{tab:BBB_Size_269}. For the frame size of 269 bytes, the HMAC-SHA256 algorithm reports an almost equivalent mean processing time to BLAKE2s, indicating a potential performance gain when analyzing a larger amount of data in the BBB device.

\begin{figure}[pos=H]
  \centering
  \includegraphics[width=0.55\linewidth]{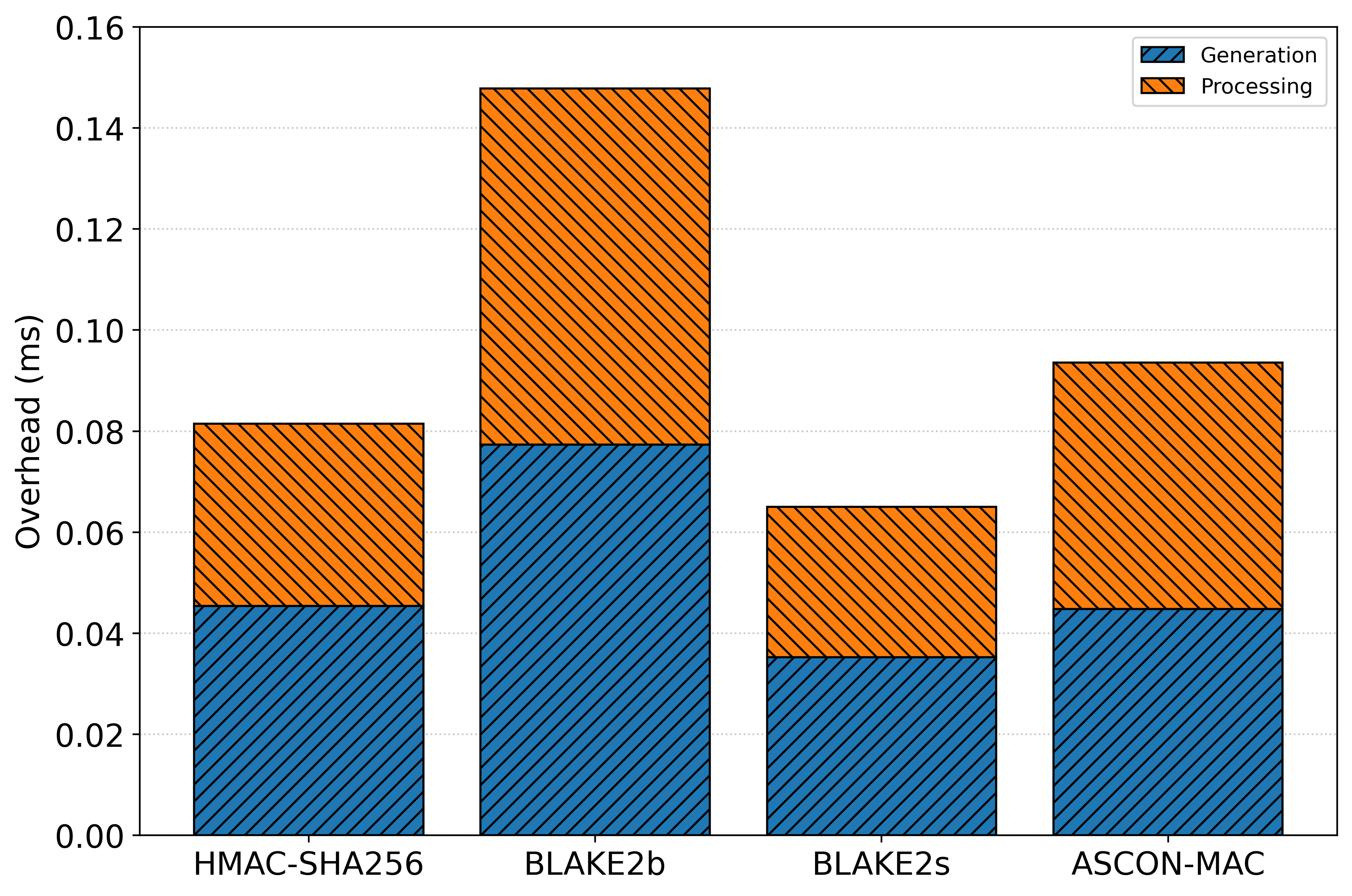}
  \caption{BeagleBone Black - Mean Overhead of the MAC Constructions for GOOSE Frame Base Size 161.}
  \label{fig:stacked_BBB_3}
\end{figure}

\begin{figure}[pos=H]
  \centering
  \includegraphics[width=0.55\linewidth]{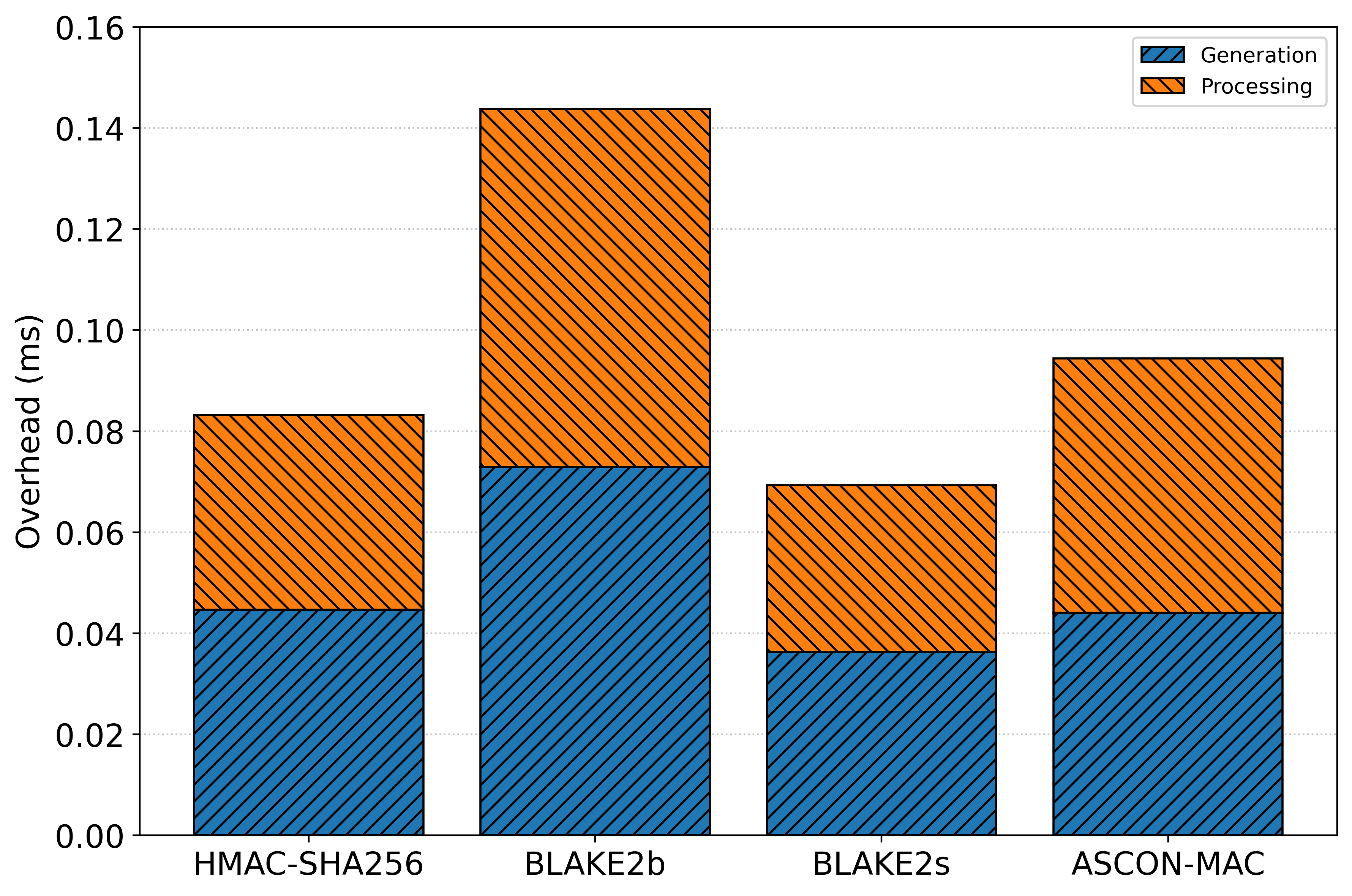}
  \caption{BeagleBone Black - Mean Overhead of the MAC Constructions for GOOSE Frame Base Size 209.}
  \label{fig:stacked_BBB_15}
\end{figure}

\begin{figure}[pos=H]
  \centering
  \includegraphics[width=0.55\linewidth]{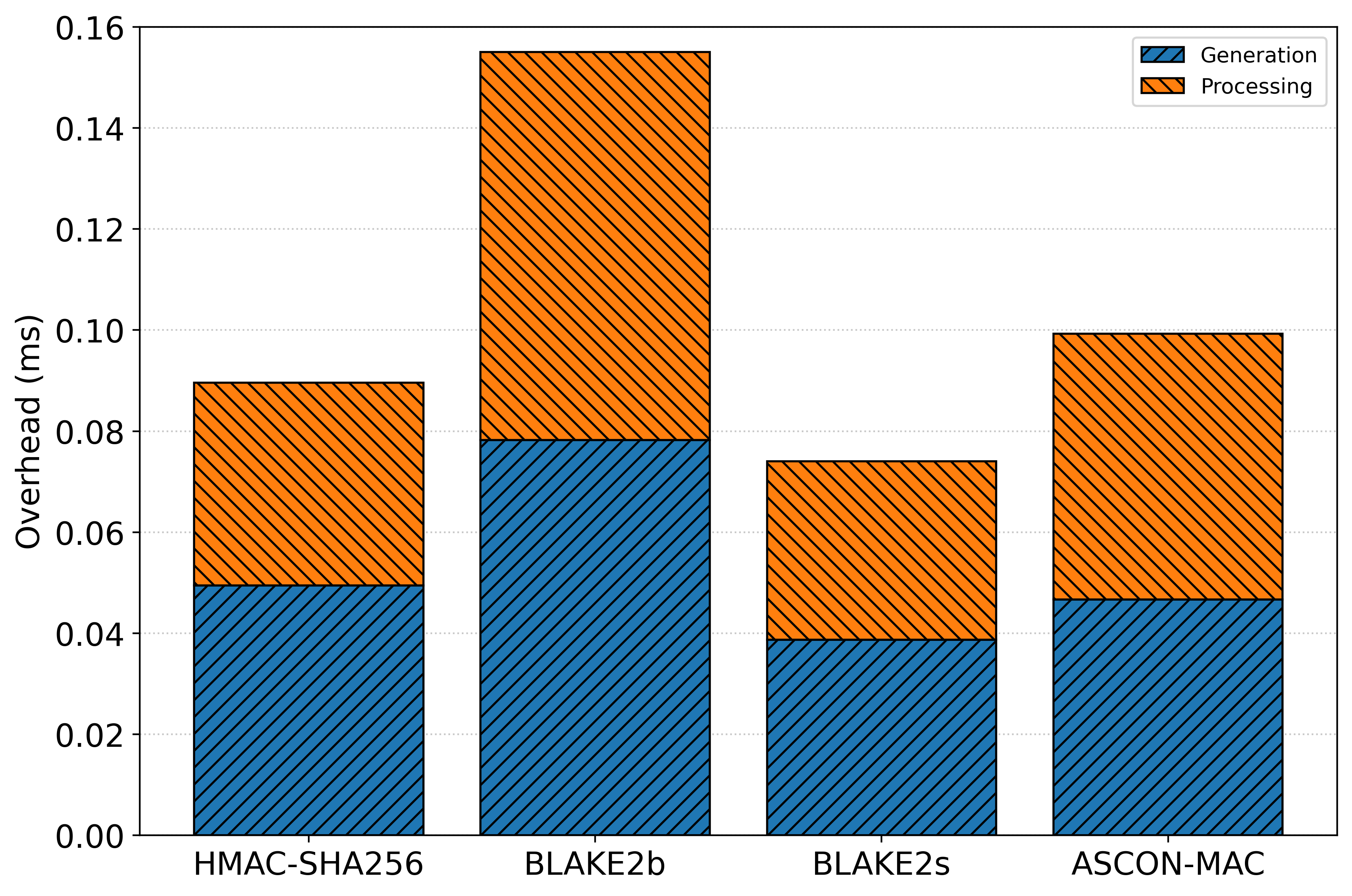}
  \caption{BeagleBone Black - Mean Overhead of the MAC Constructions for GOOSE Frame Base Size 269.}
  \label{fig:stacked_BBB_30}
\end{figure}

We also report the mean overhead introduced by each algorithm to the processing and generation of GOOSE messages, calculated as:

\begin{equation}
    O_{\mathrm{total}} = \left(T_{\mathrm{gen,crypto}} + T_{\mathrm{proc,crypto}} \right)
    -
    \left(T_{\mathrm{gen,default}} + T_{\mathrm{proc,default}}\right)
\end{equation}

where $T_{\mathrm{gen,crypto}}$ $T_{\mathrm{proc,crypto}}$ are the mean delays for generation and processing for the MAC constructions, while $T_{\mathrm{gen,default}} + T_{\mathrm{proc,default}}$ those of the default case. In Figures \ref{fig:stacked_BBB_3}, \ref{fig:stacked_BBB_15}, and \ref{fig:stacked_BBB_30}, we see once again that BLAKE2s has the overall lowest overhead, followed by HMAC-SHA256 and ASCON-MAC. BLAKE2b has the largest overhead and is almost double that reported by BLAKE2s. Furthermore, no drastic changes in the overhead are observed in any of the reported cases for the three different frame sizes, indicating consistency in the operations performed by each cryptographic algorithm.

\begin{figure}[pos=H]
  \centering
  \includegraphics[width=0.55\linewidth]{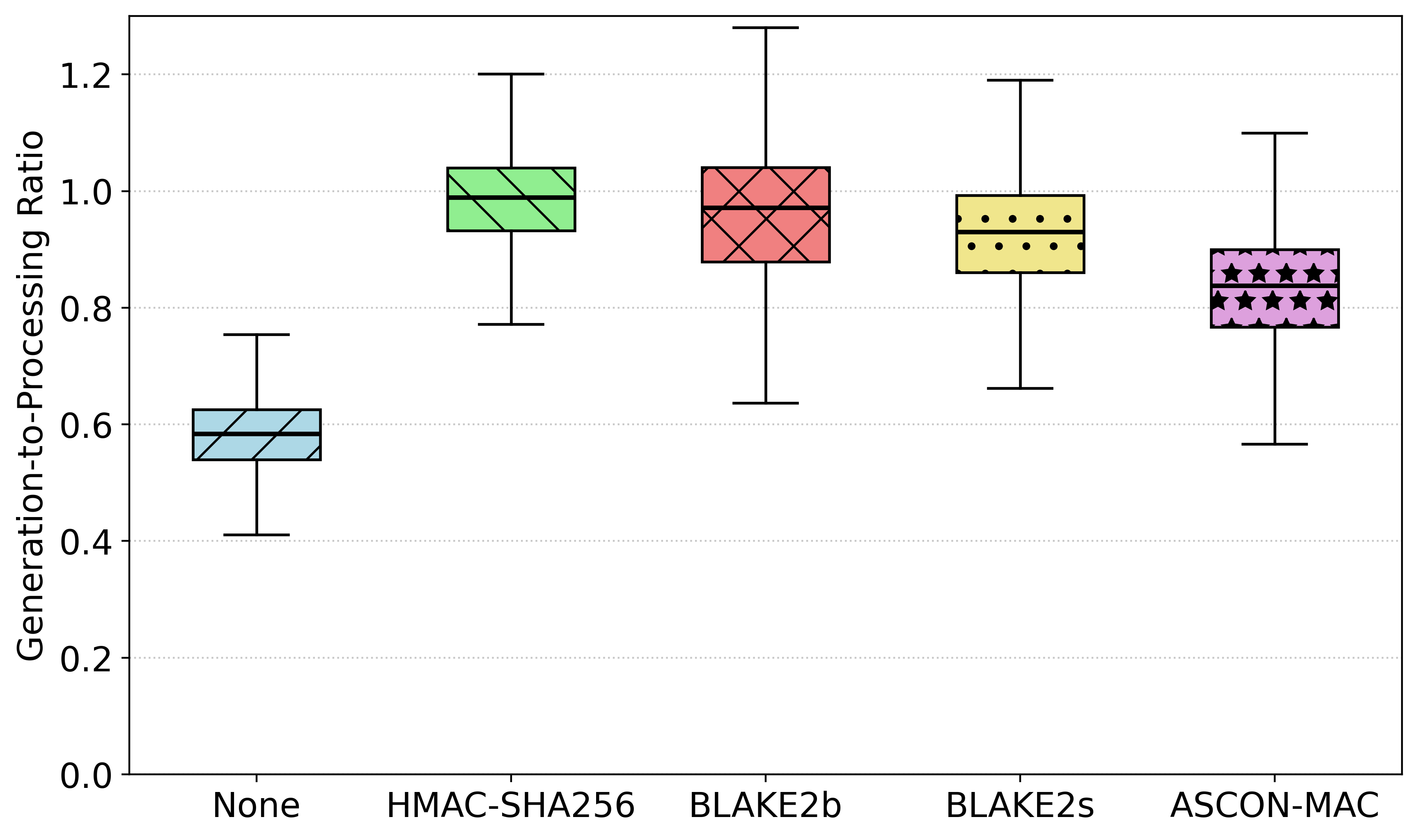}
  \caption{BeagleBone Black - Generation-to-Processing Ratio for the MAC constructions for GOOSE Frame Base Size 161.}
  \label{fig:box_BBB_3}
\end{figure}

\begin{figure}[pos=H]
  \centering
  \includegraphics[width=0.55\linewidth]{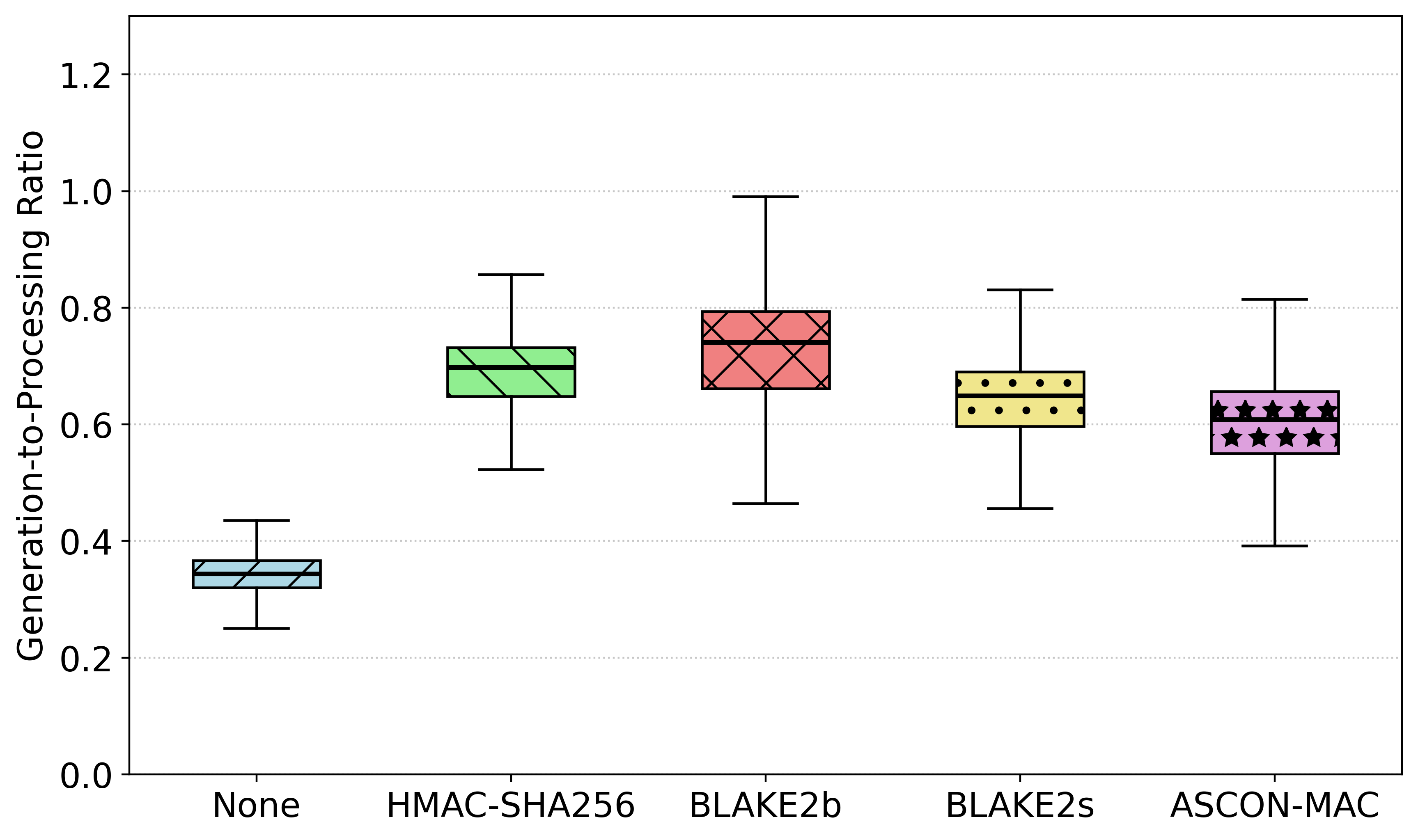}
  \caption{BeagleBone Black - Generation-to-Processing Ratio for the MAC constructions for GOOSE Frame Base Size 209.}
  \label{fig:box_BBB_15}
\end{figure}

\begin{figure}[pos=H]
  \centering
  \includegraphics[width=0.55\linewidth]{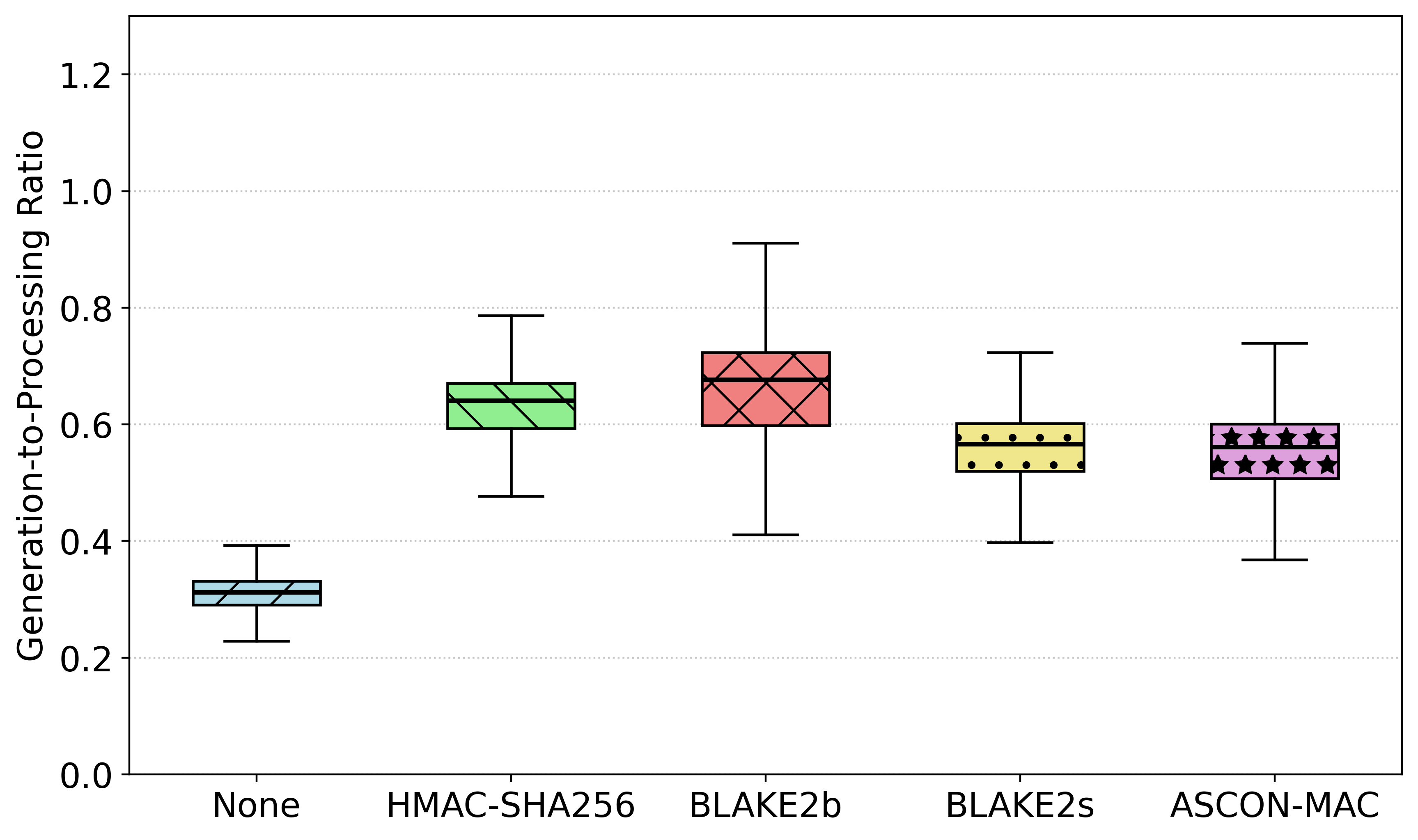}
  \caption{BeagleBone Black - Generation-to-Processing Ratio for the MAC constructions for GOOSE Frame Base Size 269.}
  \label{fig:box_BBB_30}
\end{figure}

Another factor to consider is the Generation-to-Processing (G/P) ratio, as reported in Figures \ref{fig:box_BBB_3}, \ref{fig:box_BBB_15}, and \ref{fig:box_BBB_30}. These figures provide insight into the distribution of computational effort between generation and processing. This ratio was calculated for each measurement as the generation time over the processing time, given by:

\begin{equation}
    \mathcal{R} = \left\{R_1, R_2, \ldots, R_N \right\}
\end{equation}

where:

\begin{equation}
    R_i = \frac{T_{\mathrm{gen},i}}{T_{\mathrm{proc},i}}
\end{equation}
 
with $T_{\mathrm{gen}}$ and $T_{\mathrm{proc}}$ being the generation and processing time correspondingly. A ratio $ >1$ indicates that message generation requires more execution time, while a ratio $ <1$ indicates the opposite. Based on the $N = 10,000$ observations, these ratios were calculated and their distribution was analyzed in the box plots to examine how the relative computational cost varies across different frame sizes.

In these box plots, it can be observed that as the frame size increases, the G/P ratio moves closer to zero, meaning that the processing portion (message receival, parsing and authentication/verification) dominates over the generation. The cryptographic algorithms that exhibit this behavior most obviously are BLAKE2s and ASCON-MAC, although no drastic differences are observed compared with HMAC-SHA256 and BLAKE2b.

\subsection{Device 2 - Raspberry Pi}

Similarly to the BBB, a performance analysis was conducted for the RPi platform, with the results presented in the corresponding tables for GOOSE frame base sizes of 161, 209, and 269 bytes. These tables follow the same structure, reporting mean delays and their statistical measures, and confirm the same high degree of consistency and negligible jitter observed in the BBB evaluation.

Once again, for the three different frame sizes presented in Tables \ref{tab:RPi_Size_161}, \ref{tab:RPi_Size_209} and \ref{tab:BBB_Size_269}, the most performance is gained from BLAKE2b. However, on this platform, the algorithm that comes next in terms of performance is ASCON-MAC for the combined generation and processing delay. This indicates a better fitting of ASCON-MAC in RPi, even if the hardware setup includes a 64-bit CPU and the OS is of 32-bit.

\begin{table}[pos=H]
  \caption{Raspberry Pi - Mean Delays for GOOSE Frame Base Size 161}
  \label{tab:RPi_Size_161}
  \begin{tabular}{lcccccc}
    \toprule
    Algorithm & Generation (ms) & Gen. $\sigma$ & Gen. $\sigma^2$ & Processing (ms) & Proc. $\sigma$ & Proc. $\sigma^2$\\
    \midrule
    None & 0.005505 & 0.001226 & 0.000002 & 0.008211 & 0.002312 & 0.000005 \\
    HMAC-SHA256 & 0.030519 & 0.004680 & 0.000022 & 0.031348 & 0.004815 & 0.000023 \\
    BLAKE2b & 0.040740 & 0.007305 & 0.000053 & 0.041353 & 0.007636 & 0.000058 \\
    BLAKE2s & 0.022731 & 0.004419 & 0.000020 & 0.023355 & 0.004837 & 0.000023 \\
    ASCON-MAC & 0.025060 & 0.005386 & 0.000029 & 0.027499 & 0.006326 & 0.000040 \\
  \bottomrule
\end{tabular}
\end{table}

\begin{table}[pos=H]
  \caption{Raspberry Pi - Mean Delays for GOOSE Frame Base Size 209}
  \label{tab:RPi_Size_209}
  \begin{tabular}{lcccccc}
    \toprule
    Algorithm & Generation (ms) & Gen. $\sigma$ & Gen. $\sigma^2$ & Processing (ms) & Proc. $\sigma$ & Proc. $\sigma^2$\\
    \midrule
    None & 0.008323 & 0.001598 & 0.000003 & 0.034042 & 0.004463 & 0.000020 \\
    HMAC-SHA256 & 0.035739 & 0.005427 & 0.000029 & 0.059763 & 0.006906 & 0.000048 \\
    BLAKE2b & 0.044069 & 0.007954 & 0.000063 & 0.067647 & 0.009554 & 0.000091 \\
    BLAKE2s & 0.027203 & 0.004851 & 0.000024 & 0.051233 & 0.006591 & 0.000043 \\
    ASCON-MAC & 0.029490 & 0.005847 & 0.000034 & 0.054758 & 0.008253 & 0.000068 \\
  \bottomrule
\end{tabular}
\end{table}

\begin{table}[pos=H]
  \caption{Raspberry Pi - Mean Delays for GOOSE Frame Base Size 269}
  \label{tab:RPi_Size_206}
  \begin{tabular}{lcccccc}
    \toprule
    Algorithm & Generation (ms) & Gen. $\sigma$ & Gen. $\sigma^2$ & Processing (ms) & Proc. $\sigma$ & Proc. $\sigma^2$\\
    \midrule
    None & 0.011548 & 0.001983 & 0.000004 & 0.062652 & 0.005203 & 0.000027 \\
    HMAC-SHA256 & 0.041170 & 0.005254 & 0.000028 & 0.090432 & 0.007238 & 0.000052 \\
    BLAKE2b & 0.053347 & 0.008284 & 0.000069 & 0.102998 & 0.010147 & 0.000103 \\
    BLAKE2s & 0.032094 & 0.005186 & 0.000027 & 0.081104 & 0.007225 & 0.000052 \\
    ASCON-MAC & 0.034798 & 0.005745 & 0.000033 & 0.085260 & 0.008631 & 0.000074 \\
  \bottomrule
\end{tabular}
\end{table}

Similarly to the BBB case, the processing of GOOSE frames requires more time to be performed compared with the generation. On the RPi platform, we do not observe any performance gain when analyzing a larger amount of data, as observed in the BBB. We only observe a constant difference between BLAKE2s and ASCON-MAC in generation and processing, which is $\sim$ 0.002 ms and $\sim$ 0.004 ms, respectively.

\begin{figure}[pos=H]
  \centering
  \includegraphics[width=0.6\linewidth]{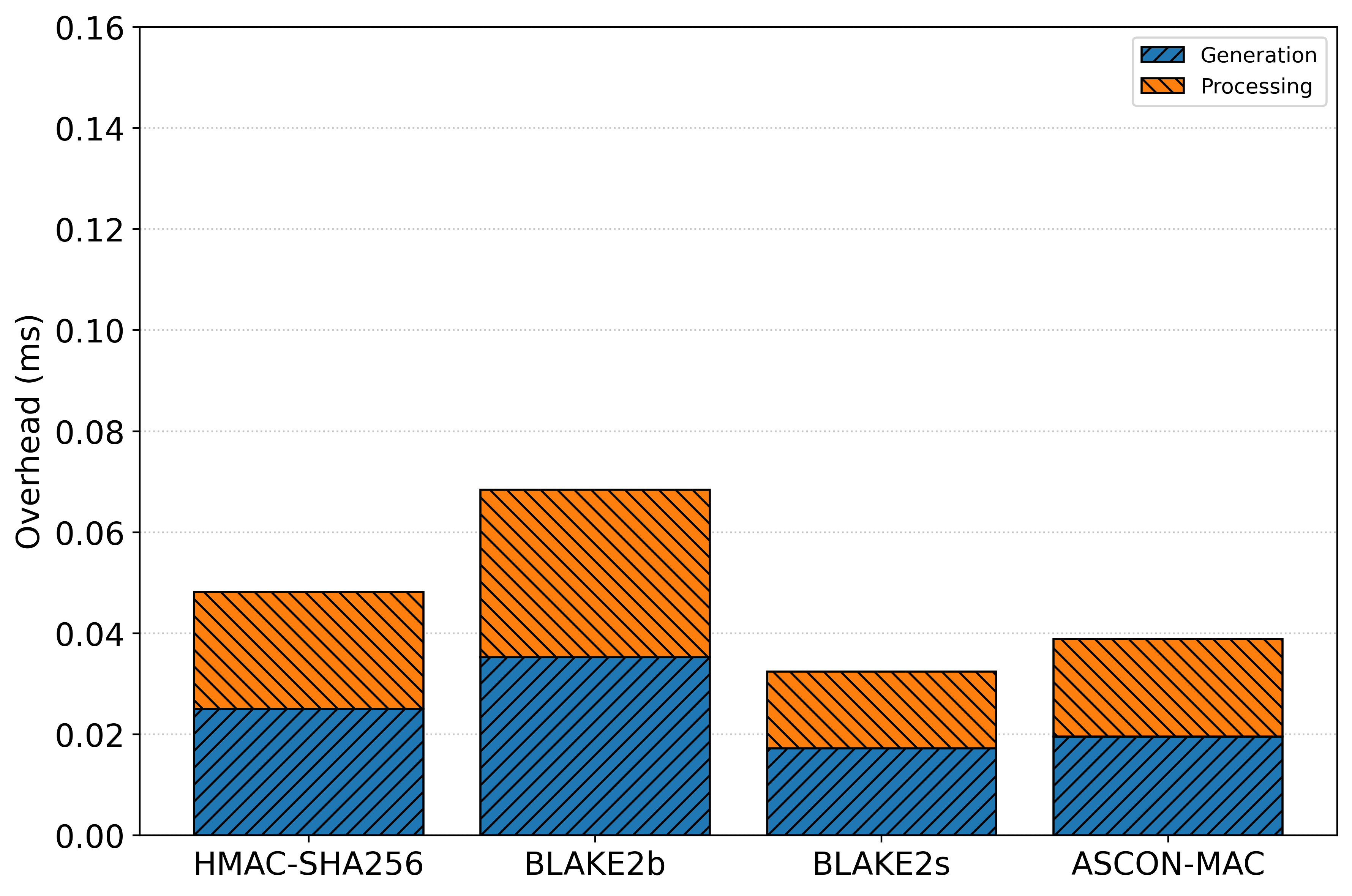}
  \caption{Raspberry Pi - Mean Overhead of the MAC Constructions for GOOSE Frame Base Size 161.}
  \label{fig:stacked_RPi_3}
\end{figure}

\begin{figure}[pos=H]
  \centering
  \includegraphics[width=0.6\linewidth]{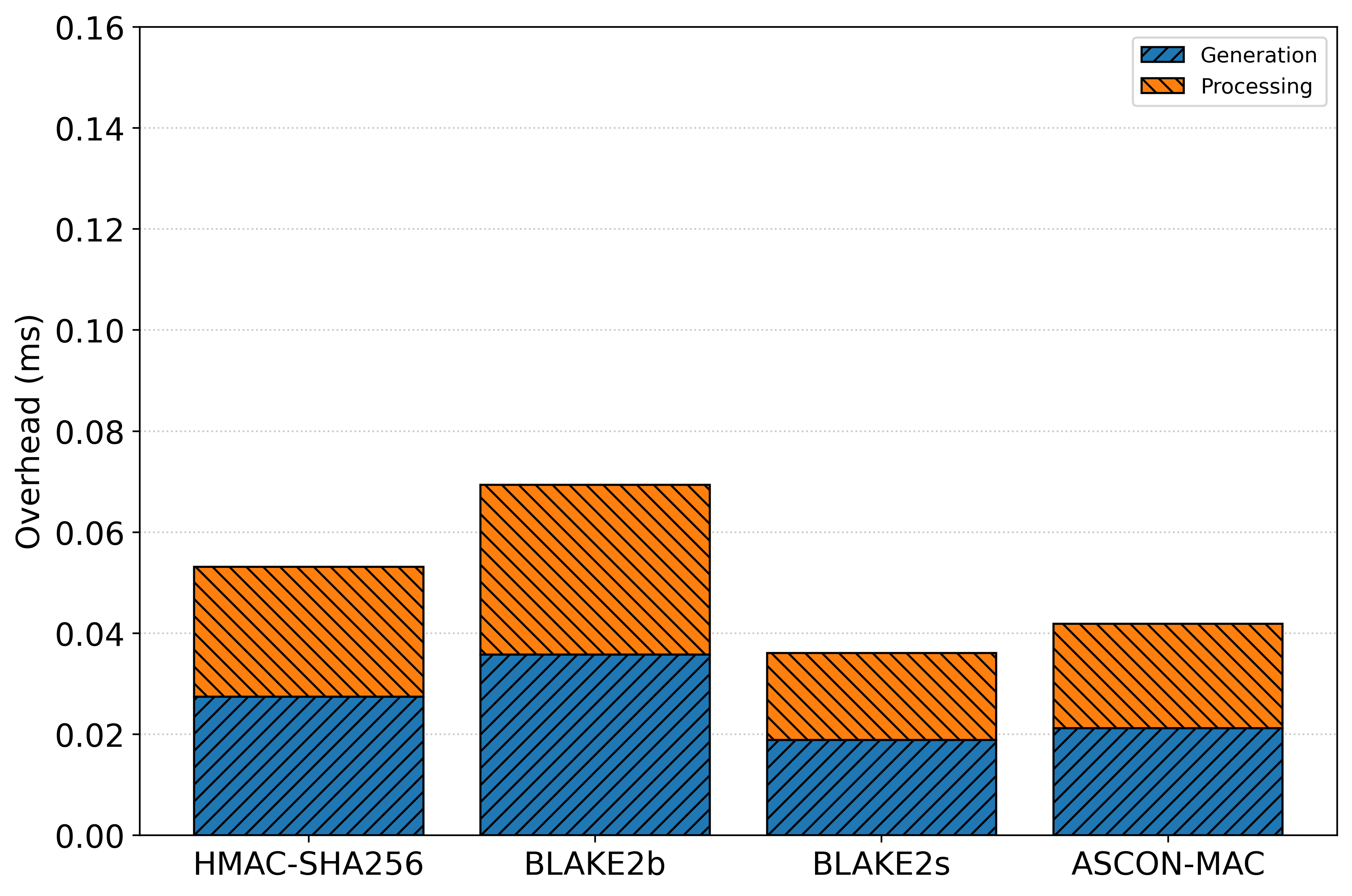}
  \caption{Raspberry Pi - Mean Overhead of the MAC Constructions for GOOSE Frame Base Size 209.}
  \label{fig:stacked_RPi_15}
\end{figure}

\begin{figure}[pos=H]
  \centering
  \includegraphics[width=0.6\linewidth]{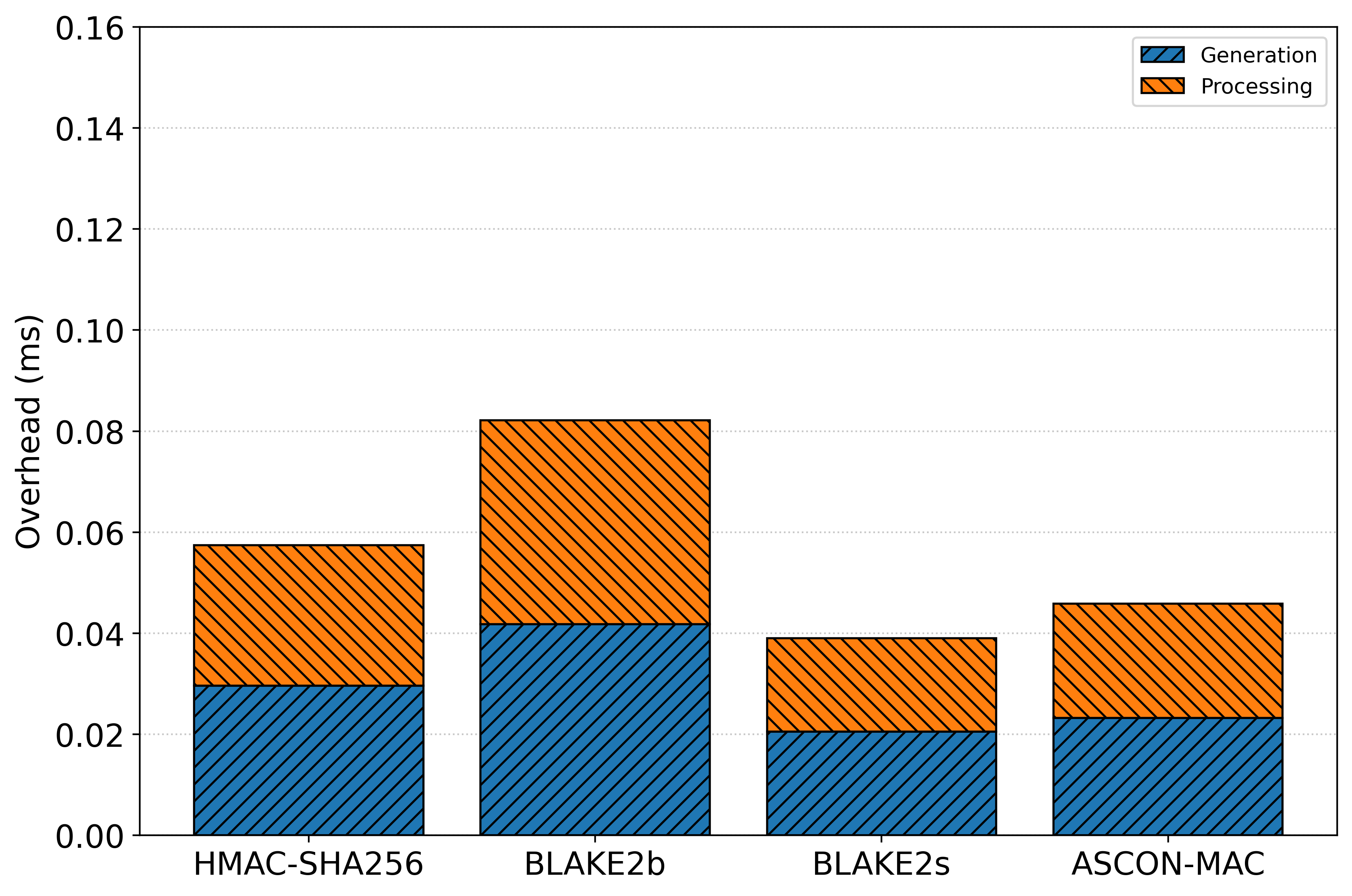}
  \caption{Raspberry Pi - Mean Overhead of the MAC Constructions for GOOSE Frame Base Size 269.}
  \label{fig:stacked_RPi_30}
\end{figure}

Analyzing the mean overhead in all three cases in Figures \ref{fig:stacked_RPi_3}, \ref{fig:stacked_RPi_15}, \ref{fig:stacked_RPi_30}, we recognize once again that BLAKE2s has the overall lowest overhead. This is followed by ASCON-MAC and then HMAC-SHA256, while once again BLAKE2b has the largest overhead and is almost double that reported by BLAKE2s. Similarly to the BBB, no drastic changes in the overhead are observed in any of the reported cases for the three different frame sizes, indicating consistency across the considered cryptographic algorithms.

\begin{figure}[pos=H]
  \centering
  \includegraphics[width=0.55\linewidth]{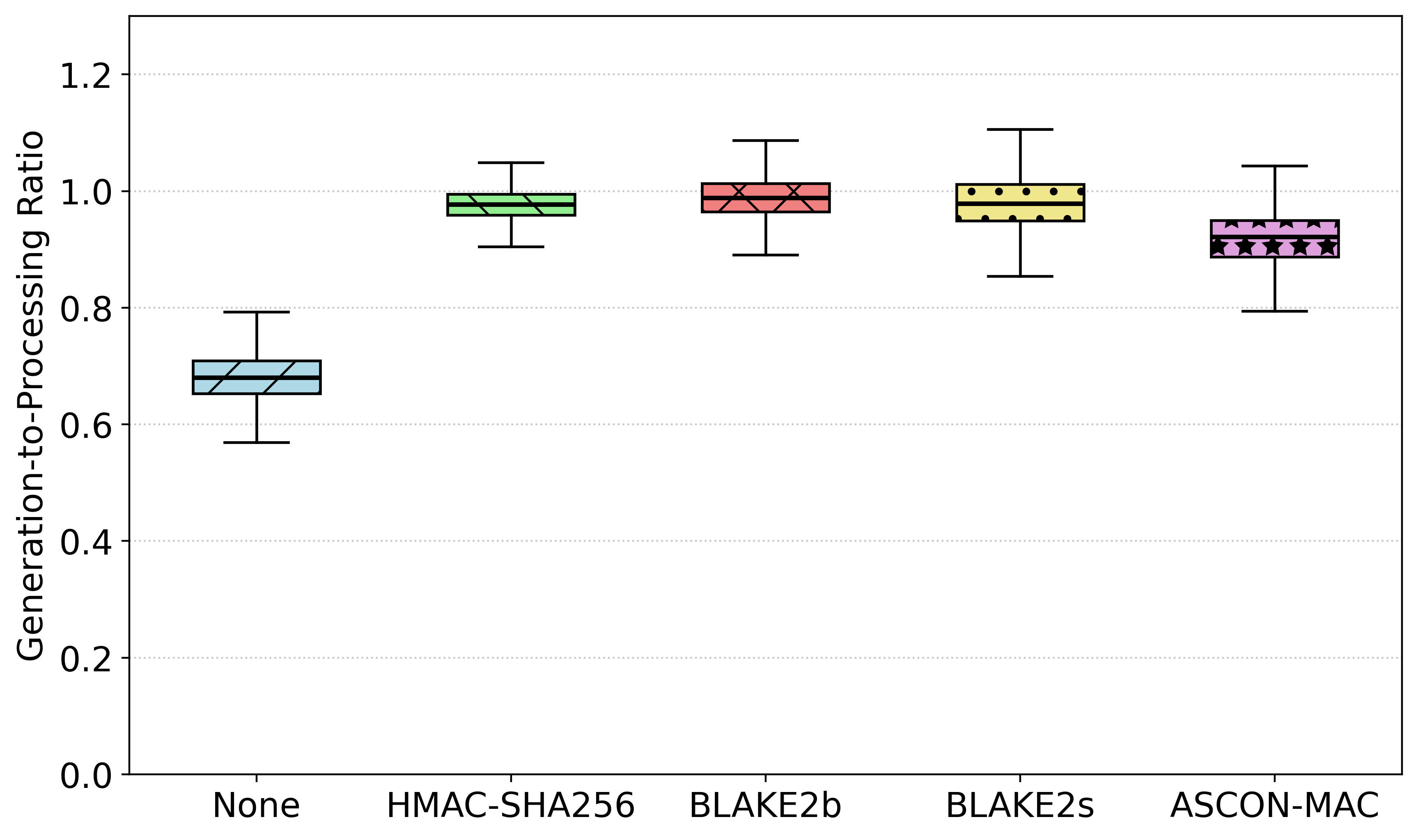}
  \caption{Raspberry Pi - Generation-to-Processing Ratio for the MAC constructions for GOOSE Frame Base Size 161.}
  \label{fig:box_RPi_3}
\end{figure}

\begin{figure}[pos=H]
  \centering
  \includegraphics[width=0.55\linewidth]{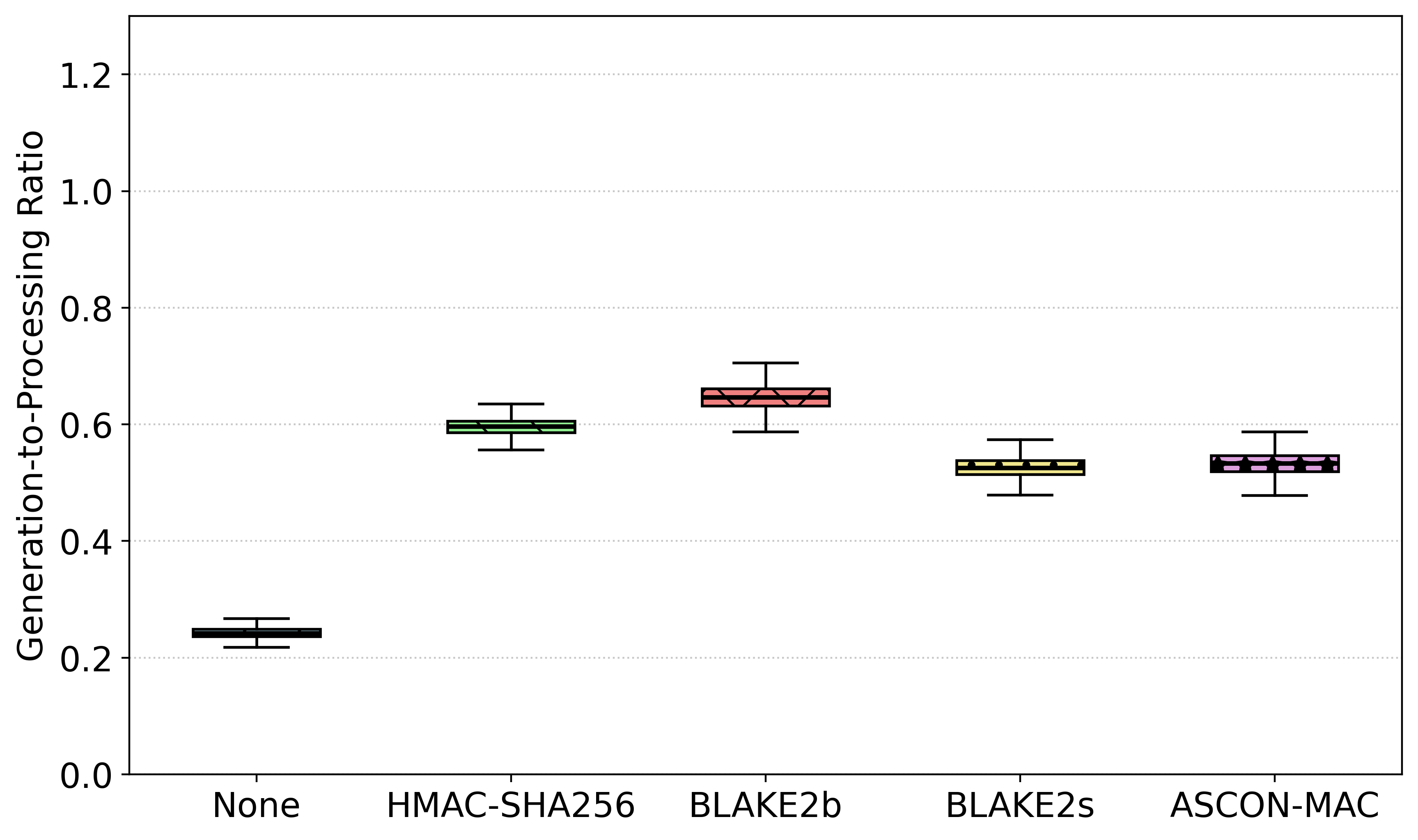}
  \caption{Raspberry Pi -Generation-to-Processing Ratio for the MAC constructions for GOOSE Frame Base Size 209.}
  \label{fig:box_RPi_15}
\end{figure}

\begin{figure}[pos=H]
  \centering
  \includegraphics[width=0.55\linewidth]{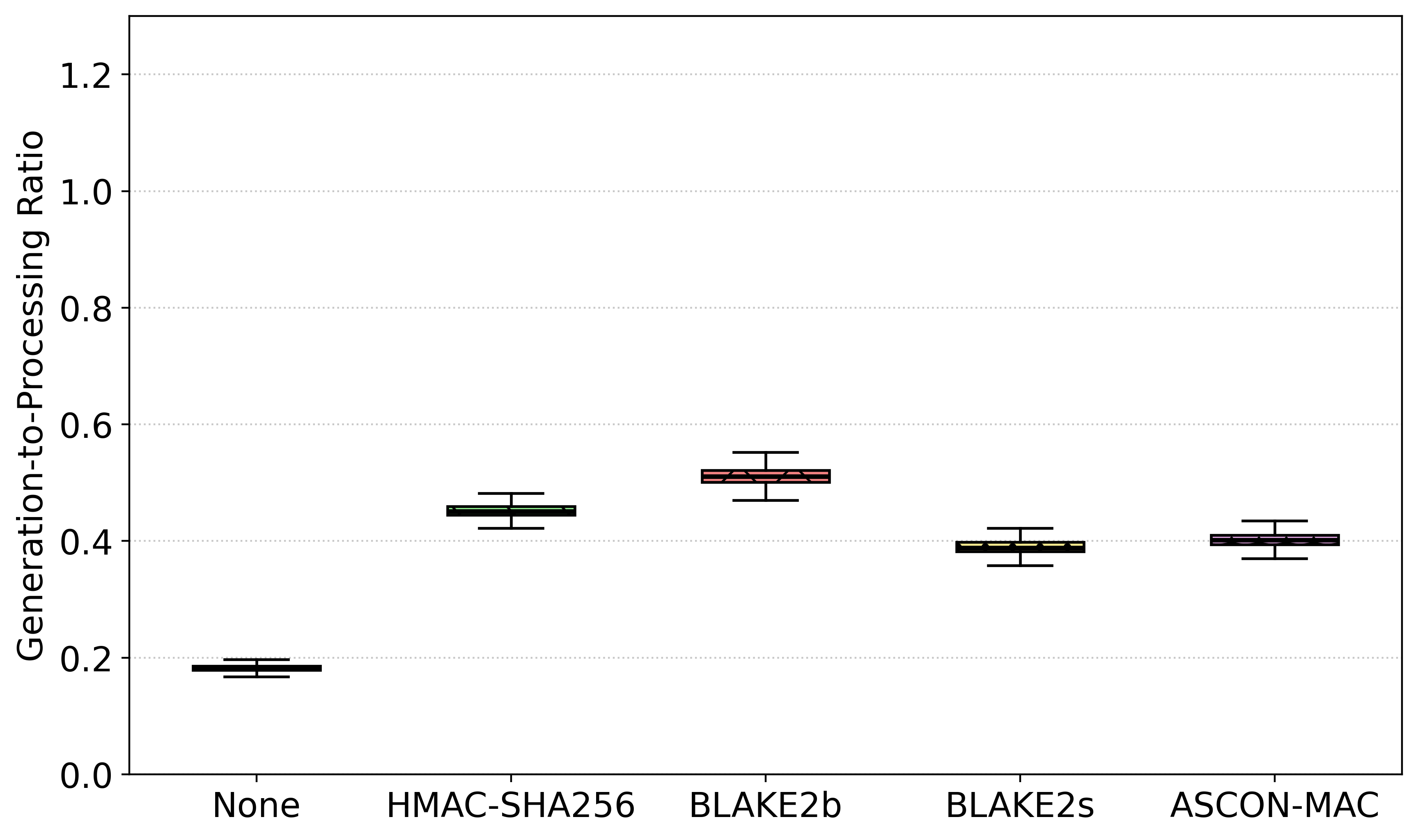}
  \caption{Raspberry Pi - Generation-to-Processing Ratio for the MAC constructions for GOOSE Frame Base Size 269.}
  \label{fig:box_RPi_30}
\end{figure}

The previous observation regarding the processing part is further reflected in the analysis of the G/P ratio in the box plots of Figures \ref{fig:box_RPi_3}, \ref{fig:box_RPi_15}, \ref{fig:box_RPi_30}. Specifically, in Figure \ref{fig:box_RPi_3}, it can be observed that ASCON's processing of GOOSE frames with base size 161 prevails more over the generation portion compared with the other three algorithms. For all frame sizes, similarly to the BBB, we see that as the frame size increases, the G/P ratio moves closer to zero, with BLAKE2s and ASCON-MAC exhibiting this behavior faster and having low spread and variability of the measurements outside the middle 50\%.

\subsection{Discussion}

Based on the obtained results, we address \textbf{RQ1}: ``How much computational overhead do different MAC constructions introduce during GOOSE communications on constrained devices?''. Overall, the results indicate that the selection of the MAC construction has a measurable, but relatively small, effect on the processing time of GOOSE messages for the considered message sizes. Among the evaluated algorithms, BLAKE2b consistently introduces the highest computational overhead on both embedded platforms. This behavior becomes more evident with the increase of the GOOSE frame size, indicating that the additional processing required by BLAKE2b becomes more noticeable for larger messages. In contrast, BLAKE2s provides the lowest generation and processing times across the considered frame sizes, on both devices. Consequently, BLAKE2s demonstrates the most consistent computational performance among the evaluated software implementations.

With regards to HMAC-SHA256 and ASCON-MAC, both constructions also demonstrate relatively low computational overhead when compared to BLAKE2b. On the BBB, HMAC-SHA256 generally provides the second-lowest overhead, while on the RPi, ASCON-MAC produces measurements that are comparable to, and in some cases lower than, those of HMAC-SHA256. Therefore, although BLAKE2s demonstrates the most consistent performance across the two platforms, the results do not indicate a substantial computational penalty for either HMAC-SHA256, ASCON-MAC or BLAKE2b for the considered message sizes. In particular, the differences between the evaluated constructions remain within the sub-millisecond range, which is of importance when considering the timing requirements associated with GOOSE communication.

With regards to the comparison between the BBB and RPi, it should be noted that a direct comparison cannot be performed, since the two platforms constitute different hardware and software configurations. More specifically, the devices differ in processor architecture, clock frequency, memory configuration, operating system, and other implementation-level characteristics. Consequently, the absolute processing times obtained on one platform cannot be directly used to compare the computational capabilities of the two devices. Nevertheless, the results reveal several commonalities between the two platforms.

These commonalities can be observed in the processing part, which becomes more significant with the increase of the GOOSE frame size, regardless of the MAC construction used. This indicates that the processing associated with the GOOSE communication stack itself contributes to the overall processing time, with this contribution becoming more apparent for larger messages. Based on the above, the measured results should not be interpreted solely as the execution time of the cryptographic primitives, since it included the existing behavior of the GOOSE portion of the libiec61850 library.

Furthermore, differences between the two platforms can also be observed. For example, for the 269-byte frame on the BBB, the processing time measured for HMAC-SHA256 approaches that of BLAKE2s, resulting in a considerably smaller difference between the two constructions compared to the other frame sizes. This behavior is not observed to the same extent on the RPi, where the relative performance of the evaluated algorithms remains different. Such variations can be attributed to the heterogeneous hardware and software environments and further demonstrate that the obtained measurements should primarily be considered within the context of the respective target platform rather than as a direct comparison between the two embedded devices.

For \textbf{RQ2}: ``How does the newly introduced ASCON-MAC algorithm affect the overall protocol performance compared to alternative cryptographic algorithms?'', the obtained results indicate that ASCON-MAC can be integrated into the GOOSE communication process without introducing a significant impact for the considered message sizes. Across the experiments, the additional overhead associated with ASCON-MAC remains at or below approximately 0.10 ms. Its behavior is particularly notable on the RPi, where ASCON-MAC provides measurements that are close to those obtained with BLAKE2s. On the BBB, its performance is somewhat less favorable compared to the RPi, although the measured overhead remains relatively small. Consequently, the results indicate that the software implementation of ASCON-MAC can provide a lightweight authentication mechanism for the considered embedded environments.

Considering the overall results, BLAKE2s provides the most consistent computational performance among the evaluated constructions. Relatively low generation and processing times are observed across the different message sizes and on both embedded platforms. HMAC-SHA256 and ASCON-MAC follow with similarly limited overhead, although their relative behavior depends on the target platform and message size. On the other hand, BLAKE2b consistently introduces the highest overhead among the evaluated constructions. This difference becomes more apparent for the larger messages, indicating that the computational cost of the selected MAC construction should be taken into consideration when evaluating security mechanisms for resource-constrained GOOSE devices.

The results obtained for ASCON-MAC are also relevant when considering its potential use in hardware-assisted implementations. The implementation evaluated in this work is software-based and, therefore, the obtained measurements do not capture possible benefits resulting from a dedicated hardware implementation. ASCON-MAC was designed as a lightweight construction with efficient hardware implementations, and a dedicated implementation could potentially reduce its computational cost further. However, the magnitude of such an improvement depends on the target processor, hardware architecture, implementation, and integration with the communication stack. Therefore, the potential advantages associated with hardware acceleration should be experimentally evaluated rather than inferred directly from the software measurements obtained in this work.

Finally, when the measured cryptographic overhead is considered in relation to the overall GOOSE timing requirements, the absolute magnitude of the overhead becomes particularly important. Even for BLAKE2b, which exhibits the highest overhead among the evaluated constructions, the additional processing time does not exceed $\sim$ 0.16 ms for the considered message sizes. When this value is considered against a GOOSE timing interval of $\leq$ 3 ms, the cryptographic processing represents only a small fraction of the available time budget. Based on the above, for GOOSE messages within the size range evaluated in this work, the computational overhead introduced by the considered MAC constructions may have a limited effect on the overall timing behavior of the protocol. Nevertheless, this observation concerns the measured cryptographic processing component only. The actual effect on the complete GOOSE communication delay, including message generation, transmission, reception, processing, synchronization, and the interaction with other system components, should be experimentally evaluated under the complete operating conditions of the target system.

\subsection{Limitations}

The conducted evaluation considers only two embedded devices, namely the BBB and RPi, which do not necessarily represent the hardware and performance characteristics of IEDs deployed in operational SASs. Furthermore, the experiments use general-purpose operating systems, and therefore the measured processing times may be affected by operating-system scheduling and other sources of nondeterminism. A larger range of devices and more deterministic execution environments (e.g. RTOS) could provide further insight into the applicability of the obtained results.

With regards to key management, the current implementation assumes that the required cryptographic keys are already available to the publisher and subscriber. Their secure storage, distribution, establishment, rotation, and revocation are not considered in this work, although these operations are relevant to the deployment of secure GOOSE communications, and are addressed within the IEC 62351 security framework, including IEC 62351-9.

In addition, the measurements consider the GOOSE generation and processing operations as a whole and do not isolate the individual processing stages, such as packet construction, authentication tag generation, transmission and reception, packet parsing, and authentication tag verification. The evaluation also considers the selected GOOSE publication period and message sizes without evaluating any of the two GOOSE retransmission behaviors \cite{makrakis_evaluation_2024}. Finally, the evaluation focuses on message authentication and integrity and does not consider authenticated encryption or the associated computational and message overhead.

%% file: 6-Conclusions.tex
\label{sec:conclusions}

The modernization of electrical SASs has introduced Ethernet-based communication according to IEC 61850, providing increased flexibility and scalability. However, the utilized GOOSE protocol was primarily designed with a focus on communication performance and interoperability rather than security. Building upon the cryptographic protection provided by IEC 62351-6 and previous research, in this work we experimentally evaluated HMAC-SHA256, BLAKE2b, BLAKE2s, and ASCON-MAC using a realistic network setup and resource-constrained devices, with the obtained data, source code, and setup made publicly available. The observations from these experiments demonstrate that the considered MAC constructions do not impact the strict sub-3 ms E2E delivery requirements of GOOSE, with BLAKE2s exhibiting the lowest measured delays across the evaluated cases.